Perspective

# Why a conscious workspace might benefit from quantum memory

**Christoph Simon**[1,2,3]

[1] Department of Physics and Astronomy, University of Calgary, Calgary, Alberta, Canada
[2] Hotchkiss Brain Institute, University of Calgary, Calgary, Alberta, Canada
[3] Institute for Quantum Science and Technology, University of Calgary, Calgary, Alberta, Canada

**Correspondence** Christoph Simon, Department of Physics and Astronomy, University of Calgary, 2500 University Drive NW, Calgary, Alberta T2N 1N4, Canada.
christoph.simon@ucalgary.ca | ORCID 0000-0003-0747-8800

## Abstract

Quantum entanglement has been proposed as a physical basis for the unity of conscious experience. I suggest that the same entangled state could serve as working memory in a conscious workspace. I propose that the workspace uses this memory to recognize patterns in recent changes that can direct attention and thereby guide action. I illustrate this possibility with a task called distributed Fourier sampling. The memory encodes an earlier observation. When a new observation arrives, the readout returns a pattern label with a probability set by how strongly the pattern correlates with the changes. Doubling the number of binary features in each observation adds just one qubit to the quantum memory. A classical memory that reproduces the sampling probabilities for every pair of observations must grow at least linearly with the number of features, even when a sufficiently small fixed error is allowed. I propose using models of the workspace, constrained by human behavior and by the brain’s limits on time and energy, to ask whether organisms face such comparisons at a scale that could justify the cost of quantum memory.

## Introduction

Sights, sounds and bodily sensations can all be experienced together as aspects of a single conscious moment (Bayne and Chalmers, 2003). One version of the binding problem asks how activity distributed across the brain gives rise to such a unified experience (Revonsuo, 1999). Simon (2019) and Neven et al. (2024) proposed that quantum entanglement could provide a physical basis for this unity. Two spins, for example, can share a pure state that cannot be written as a product of a state for one spin and a state for the other (Nielsen and Chuang, 2010). On this proposal, the diverse contents of a conscious moment belong to one experience because a single entangled state realizes them together.

Global workspace theory gives consciousness a functional role. Baars (1988) proposed that a shared workspace makes information available to many specialized processes. In the global neuronal workspace account, recurrent activity amplifies and sustains a representation, making its contents available to specialized systems across the brain (Mashour et al., 2020). A speaker’s words and tone can guide a reply even after they fall silent. Retaining aspects of a recent experience in this way is one function of working memory (Baars and Franklin, 2003).

I use the term *conscious workspace* for the component of working memory whose contents are experienced together. It corresponds closely to the “awareness buffer” of Allen, Baddeley and Hitch (2026), which brings together information from different sources. Other components of working memory can retain information outside awareness.

I propose that a single entangled state could both unify the contents of a conscious moment and retain a compact record of selected features for comparison with a later observation. D’Ariano and Faggin (2022) proposed a short-term quantum buffer for experience alongside classical long-term memory. Heaney (2026) explored how a global workspace in a closed quantum system could retain information in persistent correlations among its parts.

What advantage over classical memory could favor the evolution of a quantum workspace, given the likely cost of maintaining quantum coherence? Wiest (2025) suggested that a unified quantum state could help an organism act on what it senses and remembers. He cited Ventura and Martinez (2000), who argued their quantum associative memory could recall exponentially more patterns from partial cues than a Hopfield network with as many neurons. However, the recall algorithm of Ventura and Martinez requires an operation that marks all the learned patterns. For arbitrary sets, specifying this operation can require exponentially many bits as pattern length grows. As Brun et al. (2003) argued for a related scheme, information about the learned patterns retained in the retrieval mechanism also counts as storage. Counting qubits alone therefore does not establish an exponential advantage in total storage.

I propose *distributed Fourier sampling* (Montanaro, 2019) as a model of how a workspace could recognize a pattern in the changes between two observations. In associative recall, the pattern being sought was learned earlier. Here the pattern emerges only when the observer compares a new observation with the one held in memory. A single readout selects a pattern with a probability determined by how strongly it correlates with the changes. This readout requires no information about the earlier observation beyond what is retained in the quantum register. For unrestricted inputs, a quantum memory can be exponentially smaller than a classical memory that reproduces those probabilities within a small fixed error. Moreover, for generic inputs the stored qubits are entangled across every division of the register into two parts. This gives the entangled state invoked to explain unity a possible computational role.

## Recognizing patterns of change

I suggest that a conscious workspace can guide action by recognizing what several changes between two observations have in common. While you drive a familiar road, a single car edging left may barely interrupt your train of thought. When several vehicles do it near the same bend, you have a reason to look there. The pattern directs your attention before you know what the drivers are avoiding.

Distributed Fourier sampling specifies both what the workspace retains and how it compares two observations. Figure 1 illustrates the task for eight entries. The earlier observation $f$ and the later observation $g$ are each a string of $N$ binary values. Each position records a feature that the sensory system has already encoded, and the two strings use the same order. Information about $f$ must survive the delay until $g$ arrives. For $N = 2^n$, each position has an $n$-bit address $x$ specifying a combination of attributes. Writing each entry as +1 or −1 gives a change map $h(x) = f(x)g(x)$. Its value is +1 where the two observations agree and −1 where they differ.

Figure 1A follows eight vehicles traveling in the same direction. Each keeps its address. The first bit gives its initial location (0 upstream, 1 near the bend) and the second its type (0 car, 1 truck). Within each pair of vehicles of the same type at the same location, the third bit distinguishes the initially trailing vehicle (0) from the leading one (1). At the first glance, $f$ records each vehicle’s lane (+1 right, −1 left). At the next glance, $g$ records each vehicle’s current lane (Figure 1B).

The Walsh–Hadamard transform is the Fourier transform for binary addresses. For each binary label $s$, the sign pattern and the corresponding Fourier coefficient of the change map are

$$w_s(x) = (-1)^{s \cdot x}, \qquad \hat{h}(s) = \frac{1}{N} \sum_x h(x) \, w_s(x).$$

The exponent $s \cdot x$ is the sum modulo two of the address bits selected by the 1s in $s$.

The transform compares the change map with the eight fixed sign patterns in Figure 1C. Pattern 100 compares vehicles upstream (+1) with those near the bend (−1). As an address, 100 identifies one car near the bend. Pattern 010 compares cars with trucks. Pattern 001 compares the initially trailing vehicles with the initially leading ones. Pattern 110 assigns +1 where the first two bits agree and −1 where they differ. Pattern 000 assigns +1 everywhere.

**A** **Lane positions at two times**

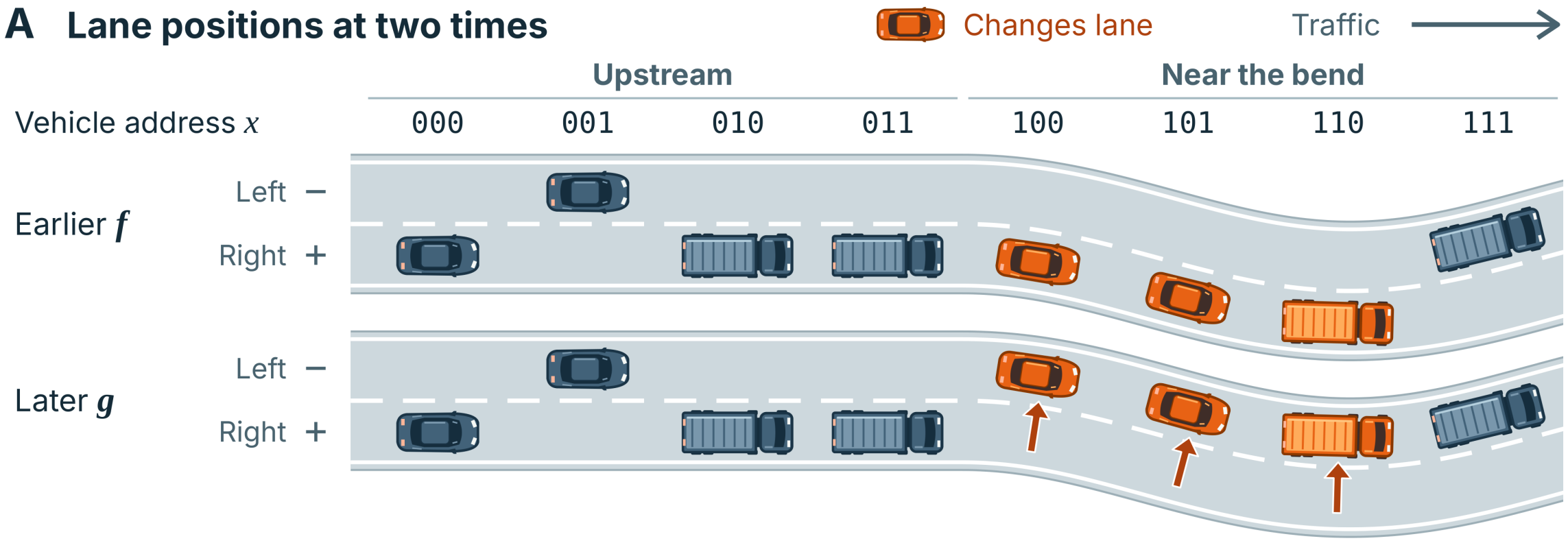

**B** **From lane positions to signs**

$h$ = +1 if unchanged

$h$ = −1 if changed

| Vehicle address $x$ | 000 | 001 | 010 | 011 | 100 | 101 | 110 | 111 |
|---|---|---|---|---|---|---|---|---|
| Earlier observation $f$ | + | − | + | + | + | + | + | − |
| Later observation $g$ | + | − | + | + | − | − | − | − |
| Change $h = fg$ | + | + | + | + | **−** | **−** | **−** | + |
| **Pattern for $s$ = 100** | **+** | **+** | **+** | **+** | **−** | **−** | **−** | **−** |

**C** **The eight Walsh patterns**

Each 1 in $s$ selects that position in $x$.

**D** **Sampling probability**

| | | Vehicle address $x$ | | | | | | | | | |
|---|---|---|---|---|---|---|---|---|---|---|---|
| Label $s$ | Selected bits | 000 | 001 | 010 | 011 | 100 | 101 | 110 | 111 | Matches with $h$ | Probability $p(s)$ |
| 000 | None | + | + | + | + | + | + | + | + | 5 | 1/16 |
| 001 | Position in pair | + | − | + | − | + | − | + | − | 3 | 1/16 |
| 010 | Vehicle type | + | + | − | − | + | + | − | − | 3 | 1/16 |
| 011 | Type, position | + | − | − | + | + | − | − | + | 5 | 1/16 |
| **100** | **Location** | **+** | **+** | **+** | **+** | **−** | **−** | **−** | **−** | **7** | **9/16** |
| 101 | Location, position | + | − | + | − | − | + | − | + | 5 | 1/16 |
| 110 | Location, type | + | + | − | − | − | − | + | + | 5 | 1/16 |
| 111 | All three | + | − | − | + | − | + | + | − | 3 | 1/16 |

The sign is − if the selected bits of $x$ contain an odd number of 1s, and + otherwise.

$p(100) = [(7 - 1)/8]^2 = 9/16$

**Figure 1. From lane changes to a sampled pattern.** **A.** Eight vehicles are observed at two successive times. Each has a three-bit address specifying its initial location, vehicle type and initial position within the pair (0 trailing, 1 leading). The three vehicles shown in orange change lanes. **B.** Multiplying the signs representing the earlier and later lane positions gives the change map $h = fg$, with +1 for vehicles that remain in their lane and −1 for those that change lanes. **C.** The eight Walsh patterns correspond to different combinations of address bits. The highlighted pattern 100 distinguishes vehicles upstream (+1) from those near the bend (−1). **D.** The Fourier coefficient $\hat{h}(s)$ is the fraction of matches with the change map minus the fraction of mismatches. Its square gives the sampling probability $p(s) = (\hat{h}(s))^2$. For pattern 100, seven matches and one mismatch give $\hat{h}(100) = (7 - 1)/8 = 3/4$, so $p(100) = (3/4)^2 = 9/16$. Five matches give a coefficient of +1/4 and three give −1/4. Both square to 1/16.

**Alt text:** Cars 100 and 101 and truck 110 move left near the bend. The other five vehicles stay in their lanes. The three lane changes give the only minus signs in the change map. Pattern 100 matches seven of eight signs. Its sampling probability is 9/16, compared with 1/16 for each other pattern.

Each of the eight vehicles either changes lanes or stays in its lane, giving $2^8 = 256$ possible change maps. Each map can be written as a unique weighted sum of the eight patterns in Figure 1C. The weight of pattern $s$ is the Fourier coefficient $\hat{h}(s)$ defined above. It is the average of $h(x)\, w_s(x)$ over all addresses. This product is +1 for a match and −1 for a mismatch, so the coefficient is the fraction of matches minus the fraction of mismatches.

For a nonzero label, the coefficient also equals the fraction that changed in the negative group minus the fraction that changed in the positive group. In Figure 1A, three of the four vehicles near the bend move left. All four upstream stay in their lanes. The coefficient for label 100 is therefore $3/4 - 0 = 3/4$.

## Reading a pattern from quantum memory

Montanaro (2019) formulated the task as communication between two parties. The first knows $f$ and sends a register to the second, who knows $g$. Communication complexity problems can also be formulated for a single observer receiving inputs at different times (Taylor et al., 2004). In this formulation, the observer retains the register prepared from $f$ until $g$ arrives. To store the earlier observation, the observer prepares an equal superposition of the addresses and gives each amplitude the sign of the corresponding entry in $f$. The resulting state occupies $n = \log_2 N$ qubits.

$$|\psi_f\rangle = \frac{1}{\sqrt{N}} \sum\nolimits_x f(x)\, |x\rangle.$$

When the later observation arrives, the observer applies its sign $g(x)$ at each address. The two signs multiply, leaving the change map $h(x)$ in the amplitudes. A Hadamard gate on each qubit then lets contributions from different addresses interfere. The states before and after these gates are

$$|\psi_h\rangle = \frac{1}{\sqrt{N}} \sum_x h(x)\, |x\rangle, \qquad H^{\otimes n} |\psi_h\rangle = \sum_s \hat{h}(s)\, |s\rangle.$$

Each address $x$ contributes $h(x)\, w_s(x)/N$ to the amplitude of label $s$. These contributions add to the Fourier coefficient $\hat{h}(s)$. By the Born rule, measuring the register returns label $s$ with probability $p(s) = (\hat{h}(s))^2$, as required for distributed Fourier sampling (Montanaro, 2019, Eq. 1). Strong correlations of either sign make a label more likely.

For label 100, the seven contributions of +1/8 from matching addresses interfere constructively (Figure 1B). The mismatch at address 111 contributes −1/8, canceling one positive term. The amplitude is $6/8 = 3/4$, so the probability is $(3/4)^2 = 9/16$ (Figure 1D).

The sampling procedure is particularly sensitive to collective patterns of change, for which the fractions of entries that change differ appreciably between groups. When only a small fraction of all entries change, the all-zero label predominates and gives little guidance about which groups to compare.

If the three lane changes occurred at addresses 010, 011 and 110 instead, all three would involve trucks. The probability of label 010 would rise to 9/16 and that of label 100 would fall to 1/16. The readout would favor comparing cars with trucks, even though the number of changes is the same.

A driver who draws label 100 has a reason to compare the traffic near the bend with the traffic upstream. Moving the three lane changes from the bend to the upstream group would reverse the sign of the location coefficient, giving label 100 the same probability of 9/16. I suggest that the workspace makes the selected comparison available to the systems that direct gaze. Looking along the two stretches of road could then reveal where traffic is backing up or what the drivers are avoiding.

## Classical and quantum memory requirements

A classical workspace can retain the earlier observation by storing all $N$ signs, one bit per sign. Once $g$ arrives, it can compute the Fourier probabilities and sample from them. To compare this strategy with the quantum register, one has to count all information about the earlier observation available to the reader after the delay. This includes any sensory trace the reader can still consult.

For 1,024 feature combinations, 10 qubits suffice to sample the Fourier distribution exactly. Increasing the number of combinations to 1,048,576 requires only 20 qubits. Could a classical workspace achieve a similar saving by retaining just enough information to draw a single sample?

Montanaro (2019, Theorem 1) showed that the classical communication required grows at least linearly with $N$, even when a sufficiently small fixed error in the sampling probabilities is allowed. The same lower bound applies to memory, since the first observer could simply send the contents of that memory to the second. For sufficiently large $N$, the quantum memory advantage is therefore exponential.

A small quantum memory may still be costly to prepare. The quantum protocol assumes that the signs of each observation can be applied coherently across the register. Encoding sensory inputs in this form costs resources, and each independent sample requires a fresh preparation. For a smaller memory to confer an evolutionary advantage, the exponential memory saving would have to outweigh any extra cost of encoding the observations, maintaining coherence and reading the state in time to act.

Structured inputs may reduce the cost of preparing the quantum memory. For example, suppose that all entries whose first address bit is 1 share a common sign. A single phase flip on the first qubit suffices to make all these signs negative. A classical memory can likewise record their common sign in a single bit. An important open question is whether there are classes of structured inputs relevant to cognition for which quantum state preparation is relatively inexpensive and a substantial memory advantage survives when classical strategies can exploit the same structure.

## Entanglement in the retained memory

The hypothesis about the unity of experience concerns the entanglement of the memory state $|\psi_f\rangle$ during the interval between the two observations. To see when the register can split into two independent groups of qubits, write each address as $(a, b)$, with one group specifying $a$ and the other $b$. A product state across this division requires the signs to factor as $f(a, b) = u(a)v(b)$. Thus changing $a$ would have the same effect on the sign for every $b$. Independent random signs almost always violate this condition across every division as the register grows. The resulting state then has genuine multipartite entanglement (see also Bruß and Macchiavello, 2011). This conclusion depends on the physical encoding. In a register of qubits, the address bits correspond to distinct physical subsystems that can share an entangled state. A single N-level system can encode the same amplitudes and give the same readout. Its dimension alone supplies no physical division into subsystems to which multipartite entanglement could be attributed.

The first row of signs in Figure 1B illustrates the factorization test for a three-qubit memory. The two car addresses upstream have signs $(+, -)$, while the corresponding car addresses near the bend have signs $(+, +)$. Changing the location bit therefore preserves one sign and flips the other. A single phase factor for location could not produce both results. Applying the same test to the other two address bits rules out the remaining factorizations. The three-qubit memory is therefore entangled across every division before the second observation arrives. It would be interesting to apply the same factorization test to structured inputs characteristic of particular cognitive tasks and determine how frequently they give rise to genuine multipartite entanglement.

An unconscious sensory system could in principle perform the quantum comparison and communicate its result to a conscious workspace through classical signals. The memory advantage alone therefore leaves open which cognitive processes are conscious. I propose that the same entangled state whose relative phases help determine which pattern of change is selected for attention also gives a conscious moment its unity. If so, selection for more efficient memory could have contributed to the evolution of consciousness.

# Discussion

In machine learning, Fourier analysis can identify combinations of features that predict a class label (Heidari et al., 2021). Kang et al. (2025) used the same Fourier basis as in Figure 1 to identify interactions among features of the input to a language model. In one example, their algorithm identified the three sentences jointly relevant to answering a question among 128 sentences. Combinations of features can also be important in perception. Flies and humans detect motion from correlations among three light or dark checks even when pairs give no directional cue (Clark et al., 2014). Coding each check as $+1$ or $-1$ and multiplying the three signs gives the Walsh pattern labeled 111 in Figure 1C. I suggest that a conscious workspace could use Fourier sampling to identify informative combinations of attributes in the pattern of change between two observations. Such combinations could direct attention to a location or a type of object even when individual changes have little significance.

A quantum workspace could justify the cost of maintaining coherence if it improved decisions within the brain’s limits on memory, time and energy. In Figure 1A, eight classical bits suffice to record the initial lane of every vehicle. A substantial memory advantage would require a task in which many more independently varying features could affect the decision.

Team sports offer a way to study decisions that could place large demands on a workspace. A soccer midfielder may need to remember several teammates’ runs because a defender’s next move could open a passing lane to a player already out of view. Given similar passing options, do earlier runs and defenders’ responses help predict where the midfielder looks next and whom they pass to? One could test this by synchronizing eye-tracking data with match footage. Pass completion would provide a separate measure of success. AI systems and robots make it possible to measure what a successful strategy retains. The B-Human soccer robots can log estimates of the ball’s motion and players’ positions for replay (Röfer et al., 2025). In simulation, agents trained with progressively smaller memories could be tested on how often they find an open teammate in unfamiliar plays under the same viewing conditions and deadline. At comparable pass completion rates, one could ask whether agents and midfielders look first toward the same runner in similar plays. In a shared-workspace model (Goyal et al., 2022), one could independently vary the memory capacities of the workspace and the sensory modules. For example, one could determine how much workspace memory is required to achieve a given pass completion rate with and without access to a sensory record of the runners’ earlier positions.

A classical solution on electronic hardware leaves open the possibility of a quantum advantage in biology. Neurons signal much more slowly than transistors switch, and the entire human brain uses roughly 20 W (Furber, 2016). A robot might have time to search stored images for a passing option that a midfielder must recognize at once. A spiking workspace model (Dehaene, Sergent and Changeux, 2003) could provide a classical comparison under biological constraints. At matched performance, the comparison should include the time and energy each strategy needs to encode, retain and read the information. Human choices and response times could test predictions on which the models differ.

The potential advantage of quantum memory extends beyond recognizing patterns of change. Several other memory tasks admit an exponential quantum advantage when a later cue determines how the stored information will be used. In hidden matching, the cue pairs positions in a remembered string of $N$ bits. The observer chooses one pair and reports whether its entries agree. When $N$ is a power of two, a register of $\log_2 N$ qubits suffices for an exact answer. A classical memory that answers with bounded error requires at least a constant times the square root of $N$ bits for large $N$ (Bar-Yossef, Jayram and Kerenidis, 2004, 2008). A workspace might use such a comparison when a cue pairs earlier signals by possible common source and agreement within a pair helps decide which source to inspect. In the vector-in-subspace problem, the later cue specifies two orthogonal subspaces, one of which contains an earlier vector. A quantum memory identifies it exactly with exponentially less storage than a bounded-error classical protocol (Klartag and Regev, 2011). This suggests a different workspace role, classifying a remembered observation when the alternatives are supplied later. The formal advantage assumes that the encoding places the observation in one of the two subspaces.

Several physical mechanisms have been proposed for quantum information processing in the brain. Hameroff and Penrose (2014) have suggested that coherent quantum processes in neuronal microtubules contribute to consciousness. Fisher (2015) proposed that phosphorus nuclear spins in calcium phosphate clusters known as Posner molecules could serve as biological qubits. Yunger Halpern and Crosson (2019) explored how these qubits could be used for quantum computation and communication. Another possibility is that spins serve as quantum memories and photons link them (Simon, 2019). The radical pair mechanism, a quantum spin effect, is the leading explanation for the light-dependent magnetic compass of migratory birds (Hore and Mouritsen, 2016). Xu et al. (2021) showed that magnetic fields influence radical pair reactions in European robin cryptochrome 4 in vitro. The same mechanism may explain magnetic effects on superoxide levels in planarians (Rishabh et al., 2026), tadpole pigmentation and tubulin assembly (Zadeh-Haghighi et al., 2026a,b). Calculations suggest that radical-pair reactions can generate entanglement between nuclear spins (Rishabh, Zadeh-Haghighi and Simon, 2026, preprint). Ultraweak photon emission has been imaged in the living rat brain (Kobayashi et al., 1999) and in living mice (Salari et al., 2025), and optical modeling suggests that myelinated axons could guide light (Kumar et al., 2016). The required range of quantum communication depends on the spatial extent of the workspace. For example, Ward (2011) proposed that conscious experience arises from synchronized activity in the thalamus. A workspace localized there could receive classical signals from the cortex and require only short-range quantum communication. Even if spins in the brain were shown to remain entangled between observations, it would still be necessary to establish whether this entanglement contributes to the comparison of the observations and whether it plays a role in the unity of experience.

In conclusion, I propose that the entangled state that unifies a conscious moment could also retain what an organism needs from that moment to recognize a later pattern of change. In distributed Fourier sampling, a single readout yields a pattern label that could guide attention. For unrestricted inputs, this sampling task requires exponentially more classical bits than qubits. I hope that this hypothesis will stimulate future research at this fascinating interface of consciousness research, cognitive science, and quantum information science.

# Acknowledgements

I thank Hadi Zadeh-Haghighi and Rishabh for useful comments on the manuscript.

I used OpenAI’s ChatGPT (including GPT-6.2 Astra) and Codex to explore the memory comparison, check calculations, locate literature, draft and revise the text, and write code for Figure 1. I used Codex (GPT-6) to prepare the submission files. I directed the analysis, reviewed the calculations and text through successive revisions, and take full responsibility for the manuscript.

# Funding

This work was supported by the Natural Sciences and Engineering Research Council of Canada through the Discovery Grants program (RGPIN-2020-03945) and the Alliance grant Quantum Information, Chemistry, Materials and Machine Learning for Intermediate-scale Quantum Computing (QIMMIQ, ALLRP/592521-2023).

# Data availability

This Perspective draws on published work. No new datasets were generated or analysed.

# Competing interests

The author declares no competing interests.

# Author contributions

**Christoph Simon** Conceptualization, methodology, formal analysis, visualization, writing – original draft, and writing – review and editing.